\documentclass[11pt]{article}
\usepackage{times}
\usepackage[paperwidth=199.8mm,
paperheight=297mm,centering,hmargin=20mm,vmargin=20mm]{geometry}
\usepackage{authblk} % package for author list
\usepackage[bottom]{footmisc} % footnote

\usepackage[titletoc,title]{appendix} % appendix
\usepackage{changepage}

\usepackage{hyperref}
\hypersetup{colorlinks=true,citecolor=myblue,linkcolor=myblue,
filecolor=myblue,urlcolor=myblue,breaklinks=true}
\usepackage{url}
\usepackage[dvipsnames]{xcolor}
\usepackage{color}
\usepackage{framed}

\definecolor{shadecolor}{rgb}{0.9,0.9,0.9}
\definecolor{mylightgray}{RGB}{100,100,100}

\definecolor{myblue}{RGB}{0, 68, 116}
\definecolor{mycyan}{RGB}{0, 97, 91}
\definecolor{mygreen}{RGB}{2, 102, 1}
\definecolor{myorange}{RGB}{240, 102, 0}
\definecolor{myred}{RGB}{172, 23, 0}
\definecolor{mymagenta}{RGB}{140,16,73}

\usepackage{mathtools}
\usepackage{amsmath}
\usepackage{amssymb}
\usepackage[shortlabels]{enumitem}
\usepackage{graphicx,epsfig,latexsym,verbatim}
\usepackage{dsfont}
\usepackage{mathrsfs}

\usepackage{subcaption}
\usepackage{caption}
\usepackage{float}
\usepackage{tikz}
\usetikzlibrary{arrows.meta,positioning,calc,fit,matrix,backgrounds}
\usepackage{relsize}
\usepackage{pgfplots}
\pgfplotsset{compat=1.18}

\usepackage{amsthm}
\usepackage{tcolorbox}
\tcbuselibrary{skins}
\tcbuselibrary{breakable}

\definecolor{myblue}{RGB}{0,68,116}
\definecolor{mycyan}{RGB}{0,97,91}
\definecolor{mygreen}{RGB}{2,102,1}
\definecolor{myorange}{RGB}{240,102,0}
\definecolor{myred}{RGB}{172,23,0}

\newtheorem{theorem}{Theorem}

\newtheorem{boxedtheorem}[theorem]{Theorem}
\newtheorem{boxedlemma}[theorem]{Lemma}
\newtheorem{boxedprop}[theorem]{Proposition}
\newtheorem{boxedcorollary}[theorem]{Corollary}
\newtheorem{boxeddefinition}[theorem]{Definition}
\newtheorem{boxedassumption}[theorem]{Assumption}
\newtheorem{boxedremark}[theorem]{Remark}

\newtheorem{boxedexample}[theorem]{Example}

\definecolor{theoremframe}{RGB}{31,78,121}
\definecolor{theoremback}{RGB}{247,250,253}
\definecolor{lemmaframe}{RGB}{35,105,86}
\definecolor{lemmaback}{RGB}{247,252,250}
\definecolor{propframe}{RGB}{102,73,139}
\definecolor{propback}{RGB}{251,249,253}
\definecolor{corollaryframe}{RGB}{165,96,18}
\definecolor{corollaryback}{RGB}{254,251,246}
\definecolor{definitionframe}{RGB}{112,112,112}
\definecolor{definitionback}{RGB}{248,248,248}

\tcbset{
  supplement result/.style={
    enhanced jigsaw,
    breakable,
    lines before break=5,
    sharp corners,
    boxrule=0.55pt,
    left=6pt,
    right=6pt,
    oversize=0pt,
    top=6pt,
    bottom=6pt,
    before skip=9pt plus 2pt minus 1pt,
    after skip=9pt plus 2pt minus 1pt
  }
}
\tcolorboxenvironment{boxedtheorem}{
  supplement result,
  colframe=myblue,
  colback=myblue!5!white
}
\tcolorboxenvironment{boxedlemma}{
  supplement result,
  colframe=definitionframe,
  colback=definitionback
}
\tcolorboxenvironment{boxedprop}{
  supplement result,
  colframe=definitionframe,
  colback=definitionback
}
\tcolorboxenvironment{boxedcorollary}{
  supplement result,
  colframe=definitionframe,
  colback=definitionback
}
\tcolorboxenvironment{boxeddefinition}{
  supplement result,
  colframe=definitionframe,
  colback=definitionback
}
\tcolorboxenvironment{boxedassumption}{
  supplement result,
  colframe=definitionframe,
  colback=definitionback
}
\tcolorboxenvironment{boxedremark}{
  supplement result,
  colframe=myorange!70!black,
  colback=myorange!6!white
}
\tcolorboxenvironment{boxmessage}{
  supplement result,
  colframe=myorange!70!black,
  colback=myorange!6!white
}
\newtcolorbox{boxnote}{
  supplement result,
  colframe=myorange!70!black,
  colback=myorange!6!white
}
\tcolorboxenvironment{boxedexample}{
  supplement result,
  colframe=definitionframe,
  colback=definitionback
}

\newenvironment{boxtheorem}[1][]
  {\begin{boxedtheorem}[#1]}
  {\end{boxedtheorem}}
\newenvironment{boxlemma}[1][]
  {\begin{boxedlemma}[#1]}
  {\end{boxedlemma}}

\newenvironment{boxcorollary}[1][]
  {\begin{boxedcorollary}[#1]}
  {\end{boxedcorollary}}

\usepackage{colortbl}
\usepackage{pifont} % http://ctan.org/pkg/pifont
\usepackage{booktabs}
\usepackage{makecell} %To keep spacing of text in tables
\usepackage{diagbox}
\usepackage{multirow}
\newcommand{\nc}{\newcommand}
\nc{\rnc}{\renewcommand}
\nc{\<}{\langle}
\rnc{\>}{\rangle}
\nc{\bra}[1]{\langle#1|}
\nc{\ket}[1]{|#1\rangle}
\nc{\ketbra}[2]{|#1\rangle\!\langle#2|}
\nc{\braket}[2]{\langle#1|#2\rangle}
\nc{\braandket}[3]{\langle #1|#2|#3\rangle}
\nc{\proj}[1]{| #1\rangle\!\langle #1 |}
\nc{\avg}[1]{\langle#1\rangle}
\nc{\vket}[1]{\lvert#1\rangle\!\rangle}
\nc{\vbra}[1]{\langle\!\langle#1\rvert}

\nc{\rank}{\operatorname{Rank}}
\nc{\id}{{\operatorname{id}}}
\nc{\iid}{{\operatorname{iid}}}
\nc{\supp}{{\operatorname{supp}}}
\nc{\smfrac}[2]{\mbox{$\frac{#1}{#2}$}}
\nc{\tr}{\operatorname{Tr}}
\nc{\ox}{\otimes}
\nc{\floor}[1]{\lfloor #1 \rfloor}
\nc{\trans}{\mathsf T}
\nc{\img}{\mathbf{i}}

\makeatletter

\newcommand{\solidgamearrowpicture@}[3]{%
    \tikz[x=1ex,y=1ex,line cap=round,line join=round]
      \draw[line width=#3,-{Triangle[length=0.64ex,width=0.68ex]}] (0,0) -- (#1,#2);%
}
\newcommand{\opengamearrowpicture@}[3]{%
    \tikz[x=1ex,y=1ex,line cap=round,line join=round]
      \draw[line width=#3,-{Triangle[open,length=0.64ex,width=0.68ex]}] (0,0) -- (#1,#2);%
}
\newsavebox{\solidgameuparrow@display}
\newsavebox{\solidgameuparrow@text}
\newsavebox{\solidgameuparrow@script}
\newsavebox{\solidgameuparrow@scriptscript}
\newsavebox{\solidgamedownarrow@display}
\newsavebox{\solidgamedownarrow@text}
\newsavebox{\solidgamedownarrow@script}
\newsavebox{\solidgamedownarrow@scriptscript}
\newsavebox{\opengameuparrow@display}
\newsavebox{\opengameuparrow@text}
\newsavebox{\opengameuparrow@script}
\newsavebox{\opengameuparrow@scriptscript}
\newsavebox{\opengamedownarrow@display}
\newsavebox{\opengamedownarrow@text}
\newsavebox{\opengamedownarrow@script}
\newsavebox{\opengamedownarrow@scriptscript}
\AtBeginDocument{%
  \sbox{\solidgameuparrow@display}{\solidgamearrowpicture@{0}{1.62}{0.58pt}}%
  \sbox{\solidgameuparrow@text}{\solidgamearrowpicture@{0}{1.50}{0.52pt}}%
  \sbox{\solidgameuparrow@script}{\solidgamearrowpicture@{0}{1.30}{0.44pt}}%
  \sbox{\solidgameuparrow@scriptscript}{\solidgamearrowpicture@{0}{1.12}{0.38pt}}%
  \sbox{\solidgamedownarrow@display}{\solidgamearrowpicture@{0}{-1.62}{0.58pt}}%
  \sbox{\solidgamedownarrow@text}{\solidgamearrowpicture@{0}{-1.50}{0.52pt}}%
  \sbox{\solidgamedownarrow@script}{\solidgamearrowpicture@{0}{-1.30}{0.44pt}}%
  \sbox{\solidgamedownarrow@scriptscript}{\solidgamearrowpicture@{0}{-1.12}{0.38pt}}%
  \sbox{\opengameuparrow@display}{\opengamearrowpicture@{0}{1.62}{0.58pt}}%
  \sbox{\opengameuparrow@text}{\opengamearrowpicture@{0}{1.50}{0.52pt}}%
  \sbox{\opengameuparrow@script}{\opengamearrowpicture@{0}{1.30}{0.44pt}}%
  \sbox{\opengameuparrow@scriptscript}{\opengamearrowpicture@{0}{1.12}{0.38pt}}%
  \sbox{\opengamedownarrow@display}{\opengamearrowpicture@{0}{-1.62}{0.58pt}}%
  \sbox{\opengamedownarrow@text}{\opengamearrowpicture@{0}{-1.50}{0.52pt}}%
  \sbox{\opengamedownarrow@script}{\opengamearrowpicture@{0}{-1.30}{0.44pt}}%
  \sbox{\opengamedownarrow@scriptscript}{\opengamearrowpicture@{0}{-1.12}{0.38pt}}%
}
\newcommand{\gamearrowbox@}[1]{%
  \mathrel{\vcenter{\hbox{%
    \usebox{#1}%
  }}}%
}
\DeclareRobustCommand{\soliduparrow}{%
  \mathchoice
    {\gamearrowbox@{\solidgameuparrow@display}}%
    {\gamearrowbox@{\solidgameuparrow@text}}%
    {\gamearrowbox@{\solidgameuparrow@script}}%
    {\gamearrowbox@{\solidgameuparrow@scriptscript}}%
}
\DeclareRobustCommand{\soliddownarrow}{%
  \mathchoice
    {\gamearrowbox@{\solidgamedownarrow@display}}%
    {\gamearrowbox@{\solidgamedownarrow@text}}%
    {\gamearrowbox@{\solidgamedownarrow@script}}%
    {\gamearrowbox@{\solidgamedownarrow@scriptscript}}%
}
\DeclareRobustCommand{\emptyuparrow}{%
  \mathchoice
    {\gamearrowbox@{\opengameuparrow@display}}%
    {\gamearrowbox@{\opengameuparrow@text}}%
    {\gamearrowbox@{\opengameuparrow@script}}%
    {\gamearrowbox@{\opengameuparrow@scriptscript}}%
}
\DeclareRobustCommand{\emptydownarrow}{%
  \mathchoice
    {\gamearrowbox@{\opengamedownarrow@display}}%
    {\gamearrowbox@{\opengamedownarrow@text}}%
    {\gamearrowbox@{\opengamedownarrow@script}}%
    {\gamearrowbox@{\opengamedownarrow@scriptscript}}%
}

\protected\def\downarrow{\soliddownarrow}
\makeatother

\nc{\cA}{{\cal A}}
\nc{\cB}{{\cal B}}
\nc{\cC}{{\cal C}}
\nc{\cD}{{\cal D}}
\nc{\cE}{{\cal E}}
\nc{\cF}{{\cal F}}
\nc{\cG}{{\cal G}}
\nc{\cH}{{\cal H}}
\nc{\cI}{{\cal I}}
\nc{\cJ}{{\cal J}}
\nc{\cK}{{\cal K}}
\nc{\cL}{{\cal L}}
\nc{\cM}{{\cal M}}
\nc{\cN}{{\cal N}}
\nc{\cO}{{\cal O}}
\nc{\cP}{{\cal P}}
\nc{\cQ}{{\cal Q}}
\nc{\cR}{{\cal R}}
\nc{\cS}{{\cal S}}
\nc{\cT}{{\cal T}}
\nc{\cV}{{\cal V}}
\nc{\cU}{{\cal U}}
\nc{\cX}{{\cal X}}
\nc{\cY}{{\cal Y}}
\nc{\cZ}{{\cal Z}}
\nc{\cW}{{\cal W}}

\nc{\bp}{\boldsymbol{p}}
\nc{\bq}{\boldsymbol{q}}
\nc{\brho}{\boldsymbol{\rho}}
\nc{\bsigma}{\boldsymbol{\sigma}}
\nc{\bomega}{\boldsymbol{\omega}}
\nc{\bmu}{\boldsymbol{\mu}}
\nc{\bT}{\boldsymbol{T}}
\nc{\bS}{\boldsymbol{S}}

\nc{\RR}{{{\mathbb R}}}
\nc{\CC}{{{\mathbb C}}}
\nc{\FF}{{{\mathbb F}}}
\nc{\NN}{{{\mathbb N}}}
\nc{\ZZ}{{{\mathbb Z}}}
\nc{\QQ}{{{\mathbb Q}}}
\nc{\UU}{{{\mathbb U}}}
\nc{\EE}{{{\mathbb E}}}

\nc{\bH}{{\mathfrak{H}}}

\nc{\sK}{{{\mathscr{K}}}}
\nc{\sS}{{{\mathscr{S}}}}
\nc{\sT}{{{\mathscr{T}}}}
\nc{\sA}{{{\mathscr{A}}}}
\nc{\sB}{{{\mathscr{B}}}}
\nc{\sC}{{{\mathscr{C}}}}
\nc{\sE}{{{\mathscr{E}}}}
\nc{\sL}{{{\mathscr{L}}}}
\nc{\sG}{{{\mathscr{G}}}}
\nc{\sF}{{{\mathscr{F}}}}
\nc{\sI}{{{\mathscr{I}}}}
\nc{\sN}{{{\mathscr{N}}}}
\nc{\sM}{{{\mathscr{M}}}}

\nc{\Choi}{Choi-Jamio\l{}kowski }
\nc{\reg}{\infty}
\nc{\mx}{\text{\rm mx}}
\nc{\amo}{\text{\rm amo}}
\nc{\Renyi}{R\'{e}nyi }

\nc{\conv}{\operatorname{conv}}
\nc{\cvxset}{\mathscr{C}}

\nc{\RM}{{{\mathscr{R}}}}

\nc{\END}{\operatorname{End}}
\nc{\PERM}{\mathfrak{\sigma}}

\nc{\Cone}{\text{\rm Cone}}
\nc{\sep}{{\SEP}}

\nc{\DD}{{{\mathbb D}}}
\nc{\BS}{{\scriptscriptstyle \rm {BS}}}
\nc{\Sand}{{\scriptscriptstyle  \rm S}}
\nc{\Petz}{{\scriptscriptstyle  \rm P}}
\nc{\Hypo}{{\scriptscriptstyle  \rm H}}
\nc{\Meas}{{\scriptscriptstyle \rm M}}
\nc{\Proj}{{{\scriptscriptstyle \rm P}}}
\nc{\KL}{{{\scriptscriptstyle \rm KL}}}
\nc{\IS}{{{\scriptscriptstyle \rm IS}}}

\nc{\suchthat}{\text{\rm s.t.}}

\nc{\pl}{{\scalebox{0.7}{+}}}
\nc{\HERM}{\mathscr{H}}
\nc{\PSD}{\HERM_{\pl}}
\nc{\PD}{\HERM_{\pl\pl}}
\nc{\density}{\mathscr{D}}
\nc{\subdensity}{\mathscr{D}_\bullet}

\nc{\polarPSD}[1]{{#1}_{\pl}^{\circ}}
\nc{\polarPSDre}[1]{{#1}_{\pl}^{\star}}
\nc{\polarPD}[1]{{#1}_{\pl\pl}^{\circ}}

\nc{\PPT}{\text{\rm PPT}}
\nc{\Rains}{\text{\rm Rains}}
\nc{\WD}{\text{\rm WD}}
\nc{\SEP}{\text{\rm SEP}}
\nc{\PSEP}{\text{\rm PSEP}}
\nc{\CPTP}{\text{\rm CPTP}}
\nc{\POVM}{\text{\rm POVM}}
\nc{\PVM}{\text{\rm PVM}}
\nc{\CP}{\text{\rm CP}}
\nc{\adv}{\text{\rm adv}}
\nc{\spec}{\text{\rm spec}}
\nc{\poly}{\text{\rm poly}}
\nc{\End}{\operatorname{End}}
\nc{\Par}{\operatorname{Par}}
\nc{\RNG}{\operatorname{RNG}}
\nc{\STAB}{\text{\rm STAB}}
\nc{\epi}{\boldsymbol{\operatorname{epi}}}
\nc{\op}{\boldsymbol{\operatorname{op}}}

\makeatletter
\newcommand*\rel@kern[1]{\kern#1\dimexpr\macc@kerna}
\newcommand*\widebar[1]{%
  \begingroup
  \def\mathaccent##1##2{%
    \rel@kern{0.8}%
    \overline{\rel@kern{-0.8}\macc@nucleus\rel@kern{0.2}}%
    \rel@kern{-0.2}%
  }%
  \macc@depth\@ne
  \let\math@bgroup\@empty \let\math@egroup\macc@set@skewchar
  \mathsurround\z@ \frozen@everymath{\mathgroup\macc@group\relax}%
  \macc@set@skewchar\relax
  \let\mathaccentV\macc@nested@a
  \macc@nested@a\relax111{#1}%
  \endgroup
}
\makeatother
\usepackage[T1]{fontenc}
\usepackage[utf8]{inputenc}
\usepackage{microtype}
\usepackage{placeins}

\colorlet{darkblue}{myblue}
\hypersetup{
  colorlinks=true,
  linkcolor=darkblue,
  citecolor=darkblue,
  filecolor=darkblue,
  urlcolor=darkblue,
  pdftitle={Entanglement cost of simulating qubit channels},
  pdfauthor={Kun Fang},
  pdfsubject={Exact one-way channel simulation and entanglement cost under adaptive testing}
}

\newcommand{\EF}{E_{\mathrm F}}
\newcommand{\EC}{E_{\mathrm C}}
\newcommand{\ECp}{E_{\mathrm C}^{\mathrm{par}}}
\newcommand{\ECs}{E_{\mathrm C}^{\mathrm{seq}}}
\providecommand{\Tr}{\operatorname{Tr}}

\begin{document}

\title{\Large \textbf{Entanglement cost of simulating qubit channels}}
\author[1]{Kun Fang~\thanks{kunfang@cuhk.edu.cn}}
\affil[1]{\small School of Data Science, The Chinese University of Hong Kong, Shenzhen,\protect\\
  Guangdong 518172, China}
\date{December 2, 2026}

\maketitle

\begin{abstract}
We determine the entanglement cost of simulating an arbitrary qubit-to-qubit channel. The adaptive sequential cost equals the parallel cost, and both are given by the entanglement of formation of the normalized Choi state. We construct an exact one-way protocol for a single use from Wootters' decomposition of the Choi state into pure states of equal concurrence. Their common Schmidt coefficients specify a shared pure resource of minimum entanglement of formation for exact simulation. Preparing copies of this resource by entanglement dilution gives an error bound uniform over all adaptive tests. A test on local Bell pairs and the recent progress on two-qubit state theorem give the matching lower bound. We also prove that the parallel cost is additive with any finite-dimensional partner channel and showcase the explicit costs for generalized amplitude damping.
\end{abstract}

{
\small
\tableofcontents
}

\section{Introduction}
\label{sec:introduction}
The entanglement cost of a quantum channel is the asymptotic rate of shared Bell pairs needed to simulate it by local operations and classical communication (LOCC). The testing model specifies how closely the simulator must reproduce the channel. A parallel tester may entangle all inputs with a reference and measure all outputs jointly. An adaptive sequential tester may also retain a quantum memory and use earlier outputs to prepare later inputs. Wilde asked whether the stronger testing criterion can increase the entanglement cost~\cite[Section~II.B]{wilde}.

The cost of preparing the normalized Choi state $J_{\mathcal N}$ gives a lower bound in either model. Alice can prepare a Bell pair locally and send one half through the simulator. An exact simulation leaves Alice and Bob with $J_{\mathcal N}$. For a qubit-to-qubit channel, combining this test with the upper bound of Berta et al.~\cite[Eq.~(96)]{bcrsw} gives $\EC(J_{\mathcal N})\le\ECp(\mathcal N)\le\EF(J_{\mathcal N})$. Lin's two-qubit state theorem~\cite{lin} identifies $\EC(J_{\mathcal N})$ with $\EF(J_{\mathcal N})$, determining the parallel cost. The question is whether Alice and Bob can attain this rate when they must deliver each output before receiving the next input.

Theorem~\ref{thm:channel} gives an exact one-way protocol for a single use. By Wootters' equal-concurrence decomposition of $J_{\mathcal N}$~\cite{wootters}, the channel has a Kraus representation in which the operators have common singular values up to normalization. These singular values determine a shared pure state. Alice measures the input together with her share of this state and sends the outcome to Bob, whose correction implements the corresponding Kraus branch. The resource has entanglement $\EF(J_{\mathcal N})$ and attains Namiki's Choi-state lower bound for one exact use~\cite[Eq.~(1)]{namiki}. Over many uses, Alice and Bob can prepare all resource pairs before the first input arrives. The error in this preparation bounds the error of the entire interaction for every adaptive tester. Thus $\ECs(\mathcal N)=\ECp(\mathcal N)=\EF(J_{\mathcal N})$.

The same construction establishes additivity of the parallel cost when one factor is a qubit-to-qubit channel and the other is any finite-dimensional channel (Corollary~\ref{cor:channel-additivity}). Section~\ref{sec:amplitude-damping} evaluates both costs for generalized amplitude damping, including channels with no pure output. Appendix~\ref{sec:states} gives an alternative proof of Lin's state theorem based on purification.

\section{Preliminaries}
\label{sec:preliminaries}

All systems are finite dimensional. We measure entropy in bits and entanglement cost in ebits. We write $I_X$ for the identity operator on $X$, $\operatorname{id}_X$ for the identity channel, and $\psi=\ketbra{\psi}{\psi}$ for the projector onto a pure state $\ket\psi$.

\paragraph{Channels and simulation costs.}
Let $\mathcal N:A\to B$ be a channel from Alice's input qubit $A$ to Bob's output qubit $B$. Its normalized Choi state is
\begin{equation}
 J_{\mathcal N}=(\operatorname{id}_R\otimes\mathcal N)(\Phi_{RA}),
 \qquad |\Phi\rangle_{RA}=(|00\rangle+|11\rangle)/\sqrt 2 .
 \label{eq:channel-choi}
\end{equation}
An $n$-use LOCC simulator starts with $m_n$ shared Bell pairs. Its parallel simulation error is half the diamond norm of the difference between the simulated channel and $\mathcal N^{\otimes n}$. Its sequential simulation error is the supremum, over adaptive testers, of the trace distance between the final states of the simulated and ideal interactions. Here the trace distance between $\rho$ and $\sigma$ is $\tfrac12\|\rho-\sigma\|_1$. The parallel cost $\ECp(\mathcal N)$ and the sequential cost $\ECs(\mathcal N)$ are the respective infima of $\limsup_{n\to\infty}m_n/n$ over sequences of protocols with vanishing error~\cite{bcrsw,wilde}.

\paragraph{State entanglement.}
Let $S(\rho)=-\Tr(\rho\log_2\rho)$ denote the von Neumann entropy. The entanglement of a bipartite pure state $\psi_{AB}$ is $E(\psi)=S(\psi_A)$. For a bipartite state $\rho$, the entanglement of formation and the entanglement cost satisfy
\begin{equation}
 \EF(\rho)=\min_{\{p_i,\psi_i\}:\,\sum_i p_i\psi_i=\rho}
                \sum_i p_i E(\psi_i),\qquad
 \EC(\rho)=\lim_{n\to\infty}\frac1n\EF(\rho^{\otimes n}).
 \label{eq:formation}
\end{equation}
The minimum ranges over pure-state ensembles of $\rho$. The second identity gives the asymptotic LOCC preparation cost~\cite{hht}. When the bipartition needs to be explicit, we write $\EF(X:Y)_\rho=\EF(\rho_{XY})$.

\paragraph{Two-qubit states.}
Let $h_2$ be the binary entropy and define
\begin{equation}
 W(c)=h_2\!\left(\frac{1+\sqrt{1-c^2}}{2}\right),\qquad 0\le c\le1 .
 \label{eq:W}
\end{equation}
Wootters' formula expresses the entanglement of formation of a two-qubit state in terms of its concurrence, $\EF(\rho)=W(C(\rho))$~\cite{wootters}. To compute $C(\rho)$, let $\widetilde\rho=(Y\otimes Y)\bar\rho(Y\otimes Y)$, where $Y$ is the Pauli $Y$ matrix and the bar denotes entrywise conjugation in the computational basis. If $s_1\ge\cdots\ge s_4$ are the eigenvalues of $\sqrt{\sqrt\rho\,\widetilde\rho\,\sqrt\rho}$, then $C(\rho)=[s_1-s_2-s_3-s_4]_+$, where $[x]_+=\max\{x,0\}$. Wootters' construction gives a pure-state ensemble for $\rho$ in which every member has concurrence $C(\rho)$.

\section{Entanglement cost for qubit channels}
\label{sec:channels}
% Begin channelbody.tex
The concurrence of the Choi state determines a pure resource for exact simulation. We use this resource to determine the parallel and sequential entanglement costs and to prove additivity of the parallel cost.

\subsection{Exact simulation and entanglement cost}
\label{sec:channel-simulation}

For a qubit-to-qubit channel $\mathcal N$, write $c=C(J_{\mathcal N})$ for the concurrence of its normalized Choi state and set
\begin{equation}
 d_0=\frac{1+\sqrt{1-c^2}}{2},\qquad d_1=1-d_0,\qquad
 |\eta\rangle_{LB'}=\sqrt{d_0}|00\rangle+\sqrt{d_1}|11\rangle .
 \label{eq:channel-resource}
\end{equation}
Alice holds $L$ and Bob holds $B'$. The entanglement entropy of their resource is $h_2(d_0)=\EF(J_{\mathcal N})$.

\begin{boxtheorem}[Exact qubit-channel simulation and cost]
\label{thm:channel}
The state $|\eta\rangle$ in Eq.~\eqref{eq:channel-resource} suffices for exact one-way LOCC simulation of $\mathcal N$. Every pure resource for exact LOCC simulation of $\mathcal N$ admits a deterministic LOCC conversion to $|\eta\rangle$. Among all resources for one exact use, including mixed states, the minimum entanglement of formation is $\EF(J_{\mathcal N})$. The asymptotic Bell-pair costs satisfy
\begin{equation}
 \ECp(\mathcal N)=\ECs(\mathcal N)
 =\EC(J_{\mathcal N})=\EF(J_{\mathcal N})=h_2(d_0).
 \label{eq:channel-cost}
\end{equation}
One-way LOCC from Alice to Bob attains this rate. The lower bound holds for two-way LOCC.
\end{boxtheorem}

\begin{proof}
\textbf{Achievability.} We construct an exact one-use simulator with resource $|\eta\rangle$, then use it at each call of an adaptive simulation to prove $\ECs(\mathcal N)\le h_2(d_0)$.

\smallskip\noindent\emph{Step 1. Choose the Kraus representation.}
By Wootters' theorem, $J_{\mathcal N}$ has an ensemble $\{p_i,|\psi_i\rangle\}$ in which every state has concurrence $c$~\cite{wootters}. Since a pure two-qubit state with Schmidt probabilities $s,1-s$ has concurrence $2\sqrt{s(1-s)}$, every ensemble member has the same Schmidt probabilities $d_0,d_1$ as $|\eta\rangle$. Write the Schmidt decomposition and the associated Kraus operator as
\begin{equation}
 |\psi_i\rangle=\sum_{j=0}^1\sqrt{d_j}\,|a_{ij}\rangle_R|b_{ij}\rangle_B,
 \qquad K_i=\sqrt{2p_i}\sum_{j=0}^1\sqrt{d_j}\,|b_{ij}\rangle\langle\overline{a}_{ij}| .
 \label{eq:channel-kraus}
\end{equation}
The bar denotes conjugation in the computational basis of Eq.~\eqref{eq:channel-choi}. The identity $(I_R\otimes K_i)|\Phi\rangle=\sqrt{p_i}|\psi_i\rangle$ shows that the $K_i$ form a Kraus representation of $\mathcal N$. Up to the factors $\sqrt{2p_i}$, their singular values are $\sqrt{d_0}$ and $\sqrt{d_1}$~\cite[Theorem~10]{vv}.

Completeness of Alice's measurement in Step~2 will follow from $P_0=P_1=I_R/2$, where $P_j:=\sum_i p_i|a_{ij}\rangle\langle a_{ij}|$. For $c=0$, complete the Schmidt vectors to orthonormal bases on both sides. Orthonormality gives $P_0+P_1=I_R$, while trace preservation gives $d_0P_0+d_1P_1=\operatorname{Tr}_B J_{\mathcal N}=I_R/2$. If $d_0>d_1$, these identities imply the claim. If $d_0=d_1$, split each ensemble member into two copies of weight $p_i/2$ and interchange the Schmidt labels on both sides in the second copy. Together the copies contribute $p_i I_R/2$ to each $P_j$. Summing over $i$ gives the desired identity for the refined ensemble, which we use below.

\smallskip\noindent\emph{Step 2. Simulate one use exactly.}
The resource $|\eta\rangle$ supplies the factors $\sqrt{d_j}$ in Eq.~\eqref{eq:channel-kraus}. Alice measures $AL$ with effects $|m_{it}\rangle\langle m_{it}|$ and sends the outcome $(i,t)$ to Bob. He applies the unitary $V_{it}:B'\to B$ shown in Figure~\ref{fig:channel-simulation}(b). The input and output Schmidt bases determine these operations through
\begin{equation}
 |m_{it}\rangle=\sqrt{p_i}\sum_{j=0}^1(-1)^{tj}|\overline{a}_{ij}\rangle_A|j\rangle_L,
 \qquad V_{it}|j\rangle=(-1)^{tj}|b_{ij}\rangle,\qquad t=0,1.
 \label{eq:channel-measurement}
\end{equation}
Summing over $t$ cancels the off-diagonal terms on $L$. By Step~1, the sum of the effects is $2\sum_j\overline{P_j}\otimes|j\rangle\langle j|=I_{AL}$, where $\overline{P_j}$ acts on $A$ in the computational basis. For an input $|x\rangle$, the unnormalized output of branch $(i,t)$ is
\begin{equation}
 V_{it}(\langle m_{it}|_{AL}\otimes I_{B'})(|x\rangle_A\otimes|\eta\rangle_{LB'})
 =\sqrt{p_i}\sum_j\sqrt{d_j}|b_{ij}\rangle\langle\overline a_{ij}|x\rangle
 =K_i|x\rangle/\sqrt 2 .
 \label{eq:channel-branch}
\end{equation}
Let $\mathcal S:ALB'\to B$ denote this one-way LOCC map, with the classical outcome discarded, and write $\eta=|\eta\rangle\langle\eta|$. Both outcomes $(i,0)$ and $(i,1)$ have Kraus operator $K_i/\sqrt{2}$ by Eq.~\eqref{eq:channel-branch}. Summing over all outcomes gives, for any input $\rho_{QA}$ with reference $Q$,
\begin{equation}
 (\operatorname{id}_Q\otimes\mathcal S)(\rho_{QA}\otimes\eta)
 =\sum_{i,t}\tfrac12(I_Q\otimes K_i)\rho_{QA}(I_Q\otimes K_i^\dagger)
 =(\operatorname{id}_Q\otimes\mathcal N)(\rho_{QA}).
 \label{eq:channel-one-shot}
\end{equation}
\begin{figure}[tbp]
 \centering
% Begin figures-channel.tex
\begin{tikzpicture}[
  x=1cm,y=1cm,font=\small,
  panel/.style={anchor=west,font=\small\sffamily\bfseries,inner sep=0pt},
  source/.style={draw=black!55,fill=black!2,line width=.6pt,
    rounded corners=2pt,align=center,inner xsep=6pt,inner ysep=4pt},
  operation/.style={source,draw=myblue!78!black,fill=myblue!5},
  wire/.style={draw=black!83,line width=.7pt},
  quantum/.style={wire,-{Stealth[length=1.7mm,width=1.25mm]}},
  classical/.style={draw=mycyan!90!black,line width=.8pt,
    dash pattern=on 3pt off 2pt,-{Stealth[length=1.9mm,width=1.4mm]}},
  wlabel/.style={above,inner sep=1.8pt,font=\small},
  outcome/.style={wlabel,font=\small\sffamily,text=mycyan!90!black},
  terminal/.style={align=center,inner sep=1pt}
]
% A Bell input tests any exact implementation of the channel.
\node[panel] at (0,3.45) {(a)\quad Bell-input lower bound};
\node[source,minimum width=2.65cm,minimum height=1.24cm] (bell) at (1.70,2.36)
  {\sffamily Local Bell pair\\[2pt]$\lvert\Phi\rangle_{RA}$};
\node[operation,minimum width=2.50cm,minimum height=.61cm] (channel) at (6.25,1.97)
  {\sffamily Channel $\mathcal N$};
\draw[quantum] ([yshift= .39cm]bell.east) -- (10.70,2.75)
  node[pos=.42,wlabel] {\sffamily Reference $R$};
\draw[quantum] ([yshift=-.39cm]bell.east) -- (channel.west)
  node[midway,wlabel] {$A$};
\draw[quantum] (channel.east) -- (10.70,1.97)
  node[midway,wlabel] {$B$};
\draw[wire] (10.84,2.75) -- (11.01,2.75) -- (11.01,1.97) -- (10.84,1.97);
\node[terminal,anchor=west] at (11.23,2.36)
  {\sffamily Choi state\\[2pt]$J_{\mathcal N}$};

\draw[black!23,line width=.45pt] (0,1.48) -- (13.45,1.48);

% Only the external quantum input and output cross the simulator boundary.
\node[panel] at (0,1.12) {(b)\quad Exact one-way simulation};
\draw[draw=black!60,line width=.75pt,rounded corners=3pt,
      dash pattern=on 6pt off 3pt] (1.82,.71) rectangle (11.68,-2.48);
\node[fill=white,inner xsep=5pt,inner ysep=1pt,font=\small\sffamily]
  at (6.75,.71) {Effective channel $\mathcal N\colon A\to B$};

% One external wire enters Alice's measurement and one leaves Bob's correction.
\node[terminal,anchor=east] (input) at (1.24,-.23) {\sffamily Input $A$};
\node[operation,minimum width=2.92cm,minimum height=.86cm] (measure) at (3.98,-.23)
  {\sffamily Alice measures $AL$\\[2pt]
   $\{\lvert m_{it}\rangle\!\langle m_{it}\rvert\}_{i,t}$};
\node[operation,minimum width=2.55cm,minimum height=.86cm] (correct) at (9.76,-.23)
  {\sffamily Bob corrects $B'$\\[2pt]$V_{it}$};
\node[terminal,anchor=west] (output) at (12.22,-.23) {\sffamily Output $B$};
\draw[quantum] (input.east) -- (measure.west);
\draw[classical] (measure.east) -- (correct.west)
  node[midway,outcome] {Outcome $(i,t)$};
\draw[quantum] (correct.east) -- (output.west);

% The resource is part of the implementation; each party uses its own half.
\node[source,minimum width=2.65cm,minimum height=.76cm] (resource) at (6.75,-1.65)
  {\sffamily Shared resource\\[2pt]$\lvert\eta\rangle_{LB'}$};
\draw[quantum] (resource.west) -| (measure.south);
\draw[quantum] (resource.east) -| (correct.south);
\node[wlabel] at (4.73,-1.65) {$L$};
\node[wlabel] at (8.89,-1.65) {$B'$};
\end{tikzpicture}
\space % Preserve the original space at the figure input boundary.
% End figures-channel.tex

 \caption{Bell-input test and exact simulation of $\mathcal N$. (a)~Alice retains $R$ and sends $A$ through the channel, preparing $J_{\mathcal N}$ on $RB$. (b)~The dashed box implements $\mathcal N:A\to B$ using the shared state $\ket\eta$. The dashed arrow carries Alice's outcome $(i,t)$ to Bob. After his correction the branch operator is $K_i/\sqrt{2}$, yielding Eq.~\eqref{eq:channel-one-shot} upon summation over outcomes.}
 \label{fig:channel-simulation}
\end{figure}
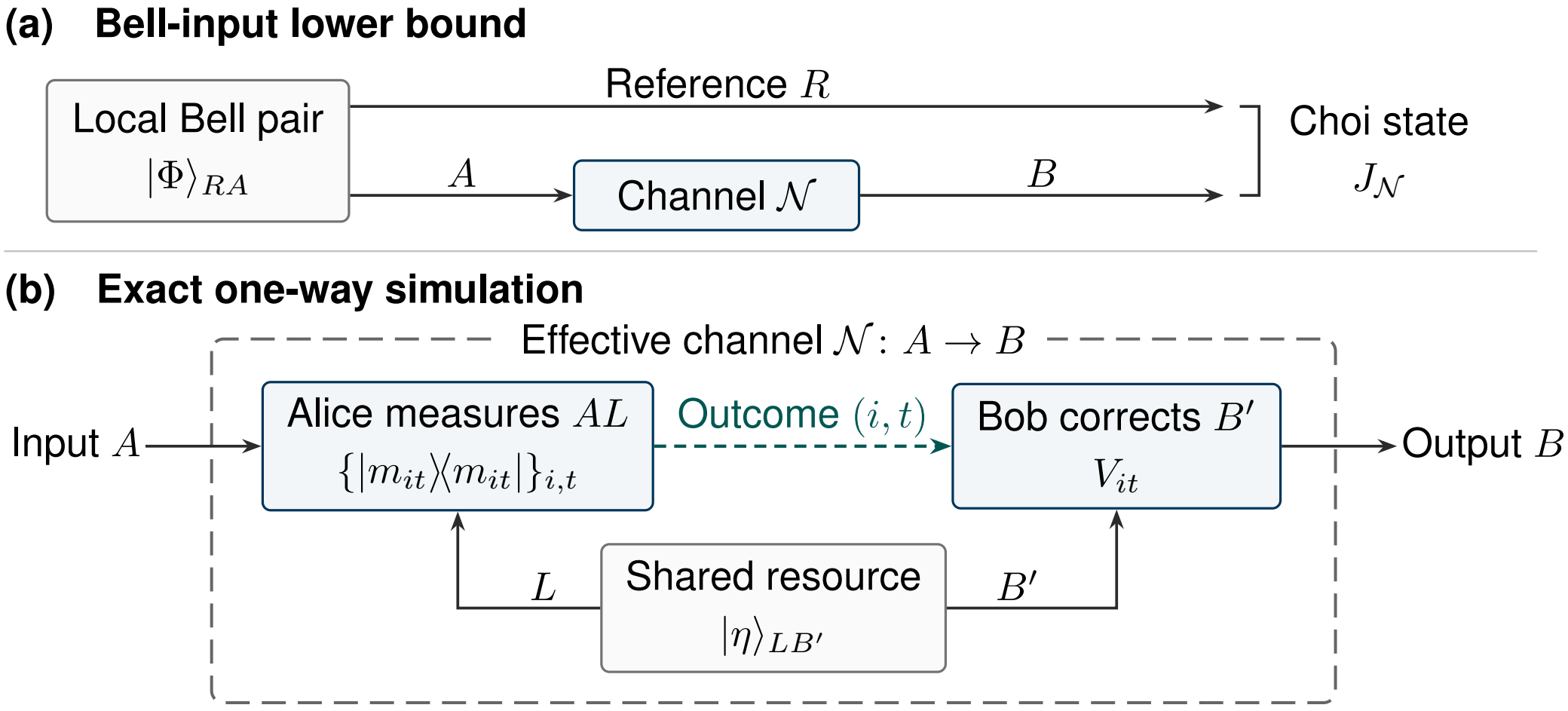

\smallskip\noindent\emph{Step 3. Pass from one use to adaptive simulation.}
On call $k$, apply $\mathcal S$ to the incoming qubit $A_k$ and the resource registers $L_kB'_k$. For a fixed adaptive tester $T$, composing its interventions with the $n$ calls defines a channel $\Gamma_T$ from the joint resource to the tester's final state. In the two-call example of Figure~\ref{fig:adaptive-simulation}, $T_1:Q_1B_1\to Q_2A_2$ transforms the first output and the retained memory into a new memory and the next input. With resource $\eta^{\otimes n}$, each fresh pair is independent of the current input and memory. Equation~\eqref{eq:channel-one-shot}, with the memory as reference, therefore gives the ideal joint state after each call by induction. In particular, $\Gamma_T(\eta^{\otimes n})=\rho_T^{\mathrm{ideal}}$, the tester's final state after $n$ uses of $\mathcal N$.

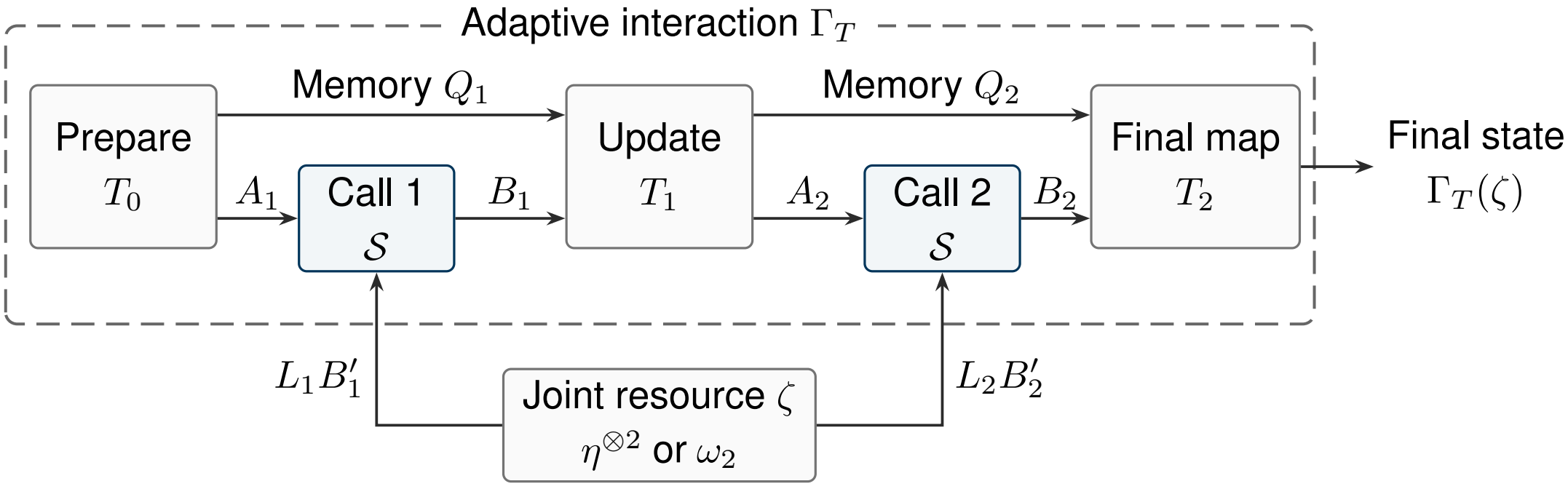
\begin{figure}[!htbp]
 \centering
% Begin figures-adaptive.tex
\begin{tikzpicture}[
  x=1cm,y=1cm,font=\small,
  gate/.style={draw=black!55,fill=black!2,line width=.6pt,rounded corners=2pt,
    align=center,inner xsep=5pt,inner ysep=3pt},
  tester/.style={gate,minimum width=1.69cm,minimum height=1.48cm},
  simulator/.style={gate,draw=myblue!78!black,fill=myblue!5,
    minimum width=1.41cm,minimum height=.86cm},
  quantum/.style={draw=black!83,line width=.7pt,
    -{Stealth[length=1.7mm,width=1.25mm]}},
  wirelabel/.style={above,inner sep=2pt},
  boundary/.style={draw=black!60,line width=.75pt,rounded corners=3pt,
    dash pattern=on 6pt off 3pt}
]
% The memory and the previous output enter the same tester intervention.
\draw[boundary] (.05,-.93) rectangle (11.94,1.78);
\node[fill=white,inner xsep=5pt,inner ysep=1pt,font=\small\sffamily]
  at (5.99,1.78) {Adaptive interaction $\Gamma_T$};
\node[tester] (prep) at (1.12,.50) {{\sffamily Prepare}\\[2pt]$T_0$};
\node[simulator] (first) at (3.42,.03) {{\sffamily Call 1}\\[2pt]$\mathcal S$};
\node[tester] (adapt) at (5.99,.50) {{\sffamily Update}\\[2pt]$T_1$};
\node[simulator] (second) at (8.56,.03) {{\sffamily Call 2}\\[2pt]$\mathcal S$};
\node[tester] (readout) at (10.86,.50) {{\sffamily Final map}\\[2pt]$T_2$};
\draw[quantum] ([yshift=.47cm]prep.east) -- ([yshift=.47cm]adapt.west)
  node[midway,wirelabel] {\sffamily Memory $Q_1$};
\draw[quantum] ([yshift=.47cm]adapt.east) -- ([yshift=.47cm]readout.west)
  node[midway,wirelabel] {\sffamily Memory $Q_2$};
\draw[quantum] ([yshift=-.47cm]prep.east) -- (first.west) node[midway,wirelabel] {$A_1$};
\draw[quantum] (first.east) -- ([yshift=-.47cm]adapt.west) node[midway,wirelabel] {$B_1$};
\draw[quantum] ([yshift=-.47cm]adapt.east) -- (second.west) node[midway,wirelabel] {$A_2$};
\draw[quantum] (second.east) -- ([yshift=-.47cm]readout.west) node[midway,wirelabel] {$B_2$};
\draw[quantum] (readout.east) -- (12.48,.50);
\node[anchor=west,align=center,inner sep=2pt] at (12.52,.50)
  {{\sffamily Final state}\\[2pt]$\Gamma_T(\zeta)$};

% Two distinct registers of the same joint state feed the two simulator calls.
\node[gate,minimum width=2.76cm] (resource) at (5.99,-1.85)
  {{\sffamily Joint resource $\zeta$}\\[2pt]$\eta^{\otimes 2}$ {\sffamily or} $\omega_2$};
\draw[quantum] (resource.west) -| (first.south);
\draw[quantum] (resource.east) -| (second.south);
\node[anchor=east,inner sep=3pt] at (3.42,-1.42) {$L_1B'_1$};
\node[anchor=west,inner sep=3pt] at (8.56,-1.42) {$L_2B'_2$};
\end{tikzpicture}
\space % Preserve the original space at the figure input boundary.
% End figures-adaptive.tex

 \caption{Two calls of the adaptive simulator. The upper wires carry the tester's quantum memory. Each call to $\mathcal S$ consumes one pair $L_kB'_k$ from the joint resource $\zeta$. For a fixed tester, both $\zeta=\eta^{\otimes 2}$ and $\zeta=\omega_2$ pass through the same channel $\Gamma_T$. Contractivity of trace distance gives Eq.~\eqref{eq:channel-adaptive-error} for any number of calls.}
 \label{fig:adaptive-simulation}
\end{figure}

Before the first call, Alice and Bob use one-way entanglement dilution~\cite{bbps,nielsen} to prepare the joint resource. For each $\delta>0$ there are dilution maps $\mathcal D_n$ such that
\[
 m_n=\lceil n(h_2(d_0)+\delta)\rceil,\qquad
 \omega_n=\mathcal D_n(\Phi^{\otimes m_n}),\qquad
 \varepsilon_n=\tfrac12\|\omega_n-\eta^{\otimes n}\|_1\longrightarrow0,
\]
where each $\Phi$ is a shared Bell pair. Indeed, a set of at most $2^{m_n}$ typical Schmidt strings of $\eta^{\otimes n}$ has total probability tending to one. By majorization, Alice and Bob can prepare the normalized truncation to those strings from $m_n$ Bell pairs. Contractivity of trace distance under $\Gamma_T$ gives
\begin{equation}
 \sup_T \tfrac12\|\Gamma_T(\omega_n)-\rho_T^{\mathrm{ideal}}\|_1
 =\sup_T \tfrac12\|\Gamma_T(\omega_n)-\Gamma_T(\eta^{\otimes n})\|_1
 \le \tfrac12\|\omega_n-\eta^{\otimes n}\|_1=\varepsilon_n .
 \label{eq:channel-adaptive-error}
\end{equation}
The bound is uniform over adaptive testers. Since $m_n/n\to h_2(d_0)+\delta$ for every $\delta>0$, it follows that $\ECs(\mathcal N)\le h_2(d_0)$.

\medskip\noindent\textbf{Converse.} A Bell input turns any channel simulator into a preparation protocol for its Choi state. We apply this test first to one exact use and then to a sequence of approximate simulations.

\smallskip\noindent\emph{Step 4. Test a single exact use.}
Suppose a shared state $\omega$ permits exact LOCC simulation. Feeding one half of a locally prepared Bell pair through the simulator converts $\omega$ to $J_{\mathcal N}$ by LOCC (Figure~\ref{fig:channel-simulation}(a)). Monotonicity of entanglement of formation gives $\EF(\omega)\ge\EF(J_{\mathcal N})=h_2(d_0)$, with equality for $\omega=\eta$ by Step~2. If the resource is counted in whole Bell pairs, one pair is necessary for $c>0$ and teleportation suffices.

For a pure resource $|\xi\rangle$, the Bell-input test also gives the deterministic conversion claim. Let $\lambda(\xi)$ be the largest squared Schmidt coefficient of $|\xi\rangle$. At each local measurement the other party's marginal is preserved on average, so convexity of the largest eigenvalue implies that the average of $\lambda$ is at least its initial value. Refine the protocol to record every local measurement outcome and measure discarded systems in local orthonormal bases. The test then produces a pure-state ensemble $\{q_k,|\varphi_k\rangle\}$ of $J_{\mathcal N}$. Each output satisfies $\lambda(\varphi_k)=f(C(\varphi_k))$ with $f(u)=(1+\sqrt{1-u^2})/2$. Since $f$ is concave and decreasing and $\sum_k q_k C(\varphi_k)\ge c$ by the convex-roof definition of concurrence,
\[
 \lambda(\xi)\le\sum_k q_k f(C(\varphi_k))
 \le f\!\left(\sum_k q_k C(\varphi_k)\right)\le f(c)=d_0 .
\]
Since $d_0+d_1=1$, the bound on the largest entry implies that the entire Schmidt probability vector of $|\xi\rangle$ is majorized by $(d_0,d_1,0,\ldots)$. Nielsen's criterion therefore gives a deterministic LOCC conversion from $|\xi\rangle$ to $|\eta\rangle$~\cite{nielsen}.

\smallskip\noindent\emph{Step 5. Test $n$ uses on local Bell pairs.}
Let $\widetilde{\mathcal N}_n$ be a parallel simulator using $m_n$ shared Bell pairs. Alice prepares $n$ additional Bell pairs locally and feeds one half of each to the simulator. Its joint output $\widetilde J_n=(\operatorname{id}_{R^n}\otimes\widetilde{\mathcal N}_n)(\Phi_{RA}^{\otimes n})$ satisfies
\[
 \tfrac12\|\widetilde J_n-J_{\mathcal N}^{\otimes n}\|_1
 \le \tfrac12\|\widetilde{\mathcal N}_n-\mathcal N^{\otimes n}\|_\diamond .
\]
Every achievable parallel rate is therefore a preparation rate for $J_{\mathcal N}$. A sequential tester can also perform any parallel test by storing its inputs and outputs, so $\EC(J_{\mathcal N})\le\ECp(\mathcal N)\le\ECs(\mathcal N)$. These inequalities hold for two-way LOCC. Lin's theorem~\cite{lin} gives $\EC(J_{\mathcal N})=\EF(J_{\mathcal N})$ for the two-qubit Choi state. Combining this identity with Step~3, we obtain
\begin{equation}
 h_2(d_0)=\EF(J_{\mathcal N})=\EC(J_{\mathcal N})
 \le \ECp(\mathcal N)\le \ECs(\mathcal N)\le h_2(d_0),
 \label{eq:channel-converse}
\end{equation}
which proves Eq.~\eqref{eq:channel-cost}.
\end{proof}

For qubit channels admitting a pure output, Tang et al.\ proved the parallel cost formula and its additivity with an arbitrary partner channel, leaving the adaptive simulation problem open~\cite[Corollary~6.2 and Section~7]{tang}. On this class, their parallel formula already gives the matching lower bound for our sequential protocol.

\subsection{Additivity with arbitrary partner channels}
\label{sec:channel-additivity}

\begin{boxcorollary}[Additivity of channel entanglement cost]
\label{cor:channel-additivity}
For every qubit-to-qubit channel $\mathcal N$ and every finite-dimensional channel $\mathcal M$,
\begin{equation}
 \ECp(\mathcal N\otimes\mathcal M)
 =\EF(J_{\mathcal N})+\ECp(\mathcal M).
 \label{eq:channel-additivity}
\end{equation}
For any product $\mathcal P=\bigotimes_{j=1}^k\mathcal N_j$ of qubit-to-qubit channels,
\begin{equation}
 \ECp(\mathcal P)=\ECs(\mathcal P)
 =\sum_{j=1}^k\ECp(\mathcal N_j)
 =\sum_{j=1}^k\ECs(\mathcal N_j)
 =\sum_{j=1}^k\EF(J_{\mathcal N_j}).
 \label{eq:qubit-product-cost}
\end{equation}
\end{boxcorollary}
\begin{proof}
For a channel $\mathcal M:X\to Y$, let $\EF(\mathcal M)$ be the maximum, over pure inputs on $QX$, of the output entanglement of formation across $Q:Y$. By Schmidt decomposition it suffices to take $Q\simeq X$. For a lower bound on $\EF(\mathcal N\otimes\mathcal M)$, take a Bell input for $\mathcal N$ and an independent maximizing input for $\mathcal M$. Lin's additivity theorem for a two-qubit state and an arbitrary bipartite partner~\cite{lin} gives $\EF(J_{\mathcal N})+\EF(\mathcal M)$ for the entanglement of formation of this product output.

For the upper bound, take any pure input on $RAX$ and first apply $\mathcal M$ to $X$. The entanglement of formation across $RA:Y$ is then at most $\EF(\mathcal M)$, with $RA$ serving as the reference. Appending $|\eta\rangle$ increases this bound by at most $E(\eta)=\EF(J_{\mathcal N})$ by subadditivity. Simulating $\mathcal N$ on $A$ is an LOCC operation, so the entanglement of formation across $R:BY$ is at most $\EF(\mathcal M)+\EF(J_{\mathcal N})$. Maximizing over inputs yields
\[
 \EF(\mathcal N\otimes\mathcal M)=\EF(J_{\mathcal N})+\EF(\mathcal M).
\]
Applying this identity to the $n$ copies of $\mathcal N$ gives $\EF((\mathcal N\otimes\mathcal M)^{\otimes n})=n\EF(J_{\mathcal N})+\EF(\mathcal M^{\otimes n})$. Divide by $n$ and use $\ECp(\mathcal T)=\lim_{n\to\infty}\EF(\mathcal T^{\otimes n})/n$~\cite{bcrsw} to obtain Eq.~\eqref{eq:channel-additivity}.

For the product $\mathcal P$, apply Eq.~\eqref{eq:channel-additivity} successively, taking the remaining factors as the partner, and apply Theorem~\ref{thm:channel} to the last factor. This gives $\ECp(\mathcal P)=\sum_j\EF(J_{\mathcal N_j})$, a lower bound on $\ECs(\mathcal P)$ because every parallel test is a sequential test.

For the matching upper bound, let $\mathcal S_j$ and $\eta_j$ be the one-use simulator and pure resource for $\mathcal N_j$ from Theorem~\ref{thm:channel}. Set $\mathcal S_{\mathcal P}=\bigotimes_j\mathcal S_j$ and $\eta_{\mathcal P}=\bigotimes_j\eta_j$. Tensoring Eq.~\eqref{eq:channel-one-shot} gives, for any joint input $\rho_{QA_1\cdots A_k}$ with reference $Q$,
\[
 (\operatorname{id}_Q\otimes\mathcal S_{\mathcal P})(\rho_{QA_1\cdots A_k}\otimes\eta_{\mathcal P})
 =(\operatorname{id}_Q\otimes\mathcal P)(\rho_{QA_1\cdots A_k}).
\]
Thus one copy of $\eta_{\mathcal P}$ suffices per product call, even for inputs entangled across factors. Its entanglement is $E(\eta_{\mathcal P})=\sum_j E(\eta_j)=\sum_j\EF(J_{\mathcal N_j})$. For every $\delta>0$, one-way dilution converts $\lceil n(E(\eta_{\mathcal P})+\delta)\rceil$ Bell pairs into a state $\omega_n$ with $\tfrac12\|\omega_n-\eta_{\mathcal P}^{\otimes n}\|_1\to0$. With $\mathcal S_{\mathcal P}$ applied once per call, Eq.~\eqref{eq:channel-adaptive-error} bounds the error for every adaptive tester by this trace distance. Letting $\delta\downarrow0$ gives $\ECs(\mathcal P)\le E(\eta_{\mathcal P})$. This matches the parallel lower bound and proves Eq.~\eqref{eq:qubit-product-cost}, since Theorem~\ref{thm:channel} identifies both costs of each factor with $\EF(J_{\mathcal N_j})$.
\end{proof}
% End channelbody.tex

\FloatBarrier

\section{Generalized amplitude damping}
\label{sec:amplitude-damping}
Let $\mathcal G_{\gamma,q}$ be the generalized amplitude damping channel with damping probability $\gamma\in[0,1]$ and bath ground-state population $q\in[0,1]$. It is a mixture of damping toward $\ket{0}$ and toward $\ket{1}$ with weights $q$ and $1-q$, respectively. Write $J_{\gamma,q}=J_{\mathcal G_{\gamma,q}}$ for its normalized Choi state. In the computational basis ordered as $00,01,10,11$, we have
\begin{equation}
 J_{\gamma,q}=\frac12
 \begin{pmatrix}
 1-(1-q)\gamma&0&0&\sqrt{1-\gamma}\\
 0&(1-q)\gamma&0&0\\
 0&0&q\gamma&0\\
 \sqrt{1-\gamma}&0&0&1-q\gamma
 \end{pmatrix}.
 \label{eq:gad}
\end{equation}
Let $a_1,\ldots,a_4$ denote the diagonal entries in this order and let $w$ denote the upper-right entry. The eigenvalues entering Wootters' formula are $\sqrt{a_1a_4}\pm w$ and $\sqrt{a_2a_3}$ (twice). Since $a_1a_4=w^2+a_2a_3$, the largest is $\sqrt{a_1a_4}+w$. Hence $C(J_{\gamma,q})=2[w-\sqrt{a_2a_3}]_+$, and Theorem~\ref{thm:channel} gives
\begin{equation}
 \ECp(\mathcal G_{\gamma,q})=\ECs(\mathcal G_{\gamma,q})
  =W\!\left(\left[\sqrt{1-\gamma}-\gamma\sqrt{q(1-q)}\right]_+\right).
 \label{eq:gad-cost}
\end{equation}
For $q=1$, Eq.~\eqref{eq:gad-cost} reduces to $h_2((1+\sqrt\gamma)/2)$ for ordinary amplitude damping. At $\gamma=1/2$, this channel has zero unassisted quantum capacity because it coincides with its complement up to an isometry~\cite[Appendix~D]{tang}. Its simulation costs approximately $0.6009$ ebits per use.

For $0<q,\gamma<1$, the two middle diagonal entries in Eq.~\eqref{eq:gad} are positive, and the determinant of the corner block is $q(1-q)\gamma^2/4>0$. The Choi state is therefore positive definite, so every pure input yields a full-rank output. The channel is also nonunital when $q\ne1/2$. These interior parameters give examples outside the pure-output class studied by Tang et al.~\cite{tang} and, for $q\ne1/2$, outside the family of qubit depolarizing channels studied in Ref.~\cite{fang}.

\section{Conclusion}
\label{sec:conclusion}
For a qubit-to-qubit channel, the Schmidt coefficients in Wootters' decomposition determine a pure resource that attains the minimum entanglement of formation for one exact use. Diluting Bell pairs into copies of this resource before the first use achieves the rate $\EF(J_{\mathcal N})$ even when later inputs depend on earlier outputs. The Bell-input test and Lin's state theorem give the matching lower bound. This exact simulator also yields additivity of the parallel cost with any finite-dimensional partner channel and an explicit cost formula for generalized amplitude damping.

\paragraph*{Note added.} During the preparation of this manuscript, we became aware of work by Dong et al.~\cite[Eq.~(7)]{dong-qubit-cost} determining the parallel entanglement cost of every qubit-to-qubit channel. Theorem~\ref{thm:channel} establishes the same rate under the stronger criterion of adaptive sequential simulation, in which a tester can use earlier outputs and a quantum memory to prepare later inputs.

\paragraph*{Acknowledgements.}
K.F. is supported in part by the National Natural Science Foundation of China (Grant Nos. 92470113 and 12404569), the Shenzhen Science and Technology Program (Grant Nos. QNXMB20250701091826036 and JCYJ20240813113519025), the Shenzhen Fundamental Research Program (Grant No. JCYJ20241202124023031), the General R\&D Projects of 1+1+1 CUHK-CUHK(SZ)-GDST Joint Collaboration Fund (Grant No. GRDP2025-022), the Guangdong Provincial Quantum Science Strategic Initiative (Grant No. GDZX2503001), and the University Development Fund (Grant No. UDF01003565). 
We acknowledge that OpenAI GPT-6 Astra was used to explore proof strategies, plot figures and support the writing of the manuscript. We
have verified AI-assisted material to the best of our knowledge
and take full responsibility for the content of this work.

% Begin references.tex
\begingroup
\normalsize
\newcommand{\etalchar}[1]{$^{#1}$}

\endgroup
% End references.tex

\appendix

\section{An alternative proof of two-qubit state theorem}
\label{sec:states}
% Begin statebody.tex
Lin's strong superadditivity theorem~\cite{lin} gives the Choi-state cost identity in Theorem~\ref{thm:channel} and the state additivity used in Corollary~\ref{cor:channel-additivity}. We give an alternative proof in which a purification argument supplies the two-qubit preparation bound.

\begin{boxtheorem}[Strong superadditivity, Lin~\cite{lin}]\label{thm:state}
Let $A$ and $B$ be qubits, and let $A'$ and $B'$ have arbitrary finite dimensions. Every state $\Omega_{AA'BB'}$ satisfies
\begin{equation}
  \EF(AA':BB')_\Omega
  \geq \EF(A:B)_\Omega+\EF(A':B')_\Omega .
  \label{eq:state-ssa}
\end{equation}
For every two-qubit state $\rho$ and finite-dimensional bipartite state $\tau$, $\EF(\rho\otimes\tau)=\EF(\rho)+\EF(\tau)$. In particular,
$\EC(\rho)=\EF(\rho)=W(C(\rho))$.
\end{boxtheorem}

For a pure state $\Omega_{AA'BB'}$, choose local measurement bases on $A$ and $B$ and form the state $\ket K$ with amplitudes $\sqrt{p_{ij}}$ from the joint outcome probabilities. The bases can be chosen so that a one-way LOCC protocol prepares $\Omega_{AB}$ from $\ket K$, giving $\EF(A:B)_\Omega\le E(K)$. This argument applies to marginals of every rank and replaces the transverse-correlation estimate and rank reduction in Lin's proof. Lin's block entropy inequality bounds the initial entanglement from below by $E(K)$ plus the average entanglement of the postmeasurement states on $A'B'$. This average is at least $\EF(A':B')_\Omega$. Together these estimates give Eq.~\eqref{eq:state-ssa}. The convex-roof definition extends it to mixed states.

\subsection{Local preparation from a balanced measurement}
\label{sec:state-preparation}

\begin{boxlemma}[Local preparation from balanced probabilities]\label{lem:preparation}
For every two-qubit state $\rho_{AB}$, there are local orthonormal bases and an $x\in[0,1]$ such that the joint measurement probabilities $p_{ij}$ and their associated pure state $\ket K$ satisfy
\begin{equation}
 (p_{ij})=\frac12\begin{pmatrix}x&1-x\\1-x&x\end{pmatrix},
 \qquad
 \ket K_{AB}=\sum_{i,j=0}^1\sqrt{p_{ij}}\,\ket{ij}.
 \label{eq:state-balanced-probs}
\end{equation}
Alice and Bob can prepare $\rho_{AB}$ exactly from $\ket K$ by one-way LOCC. In particular, $\EF(\rho_{AB})\le E(K)$.
\end{boxlemma}

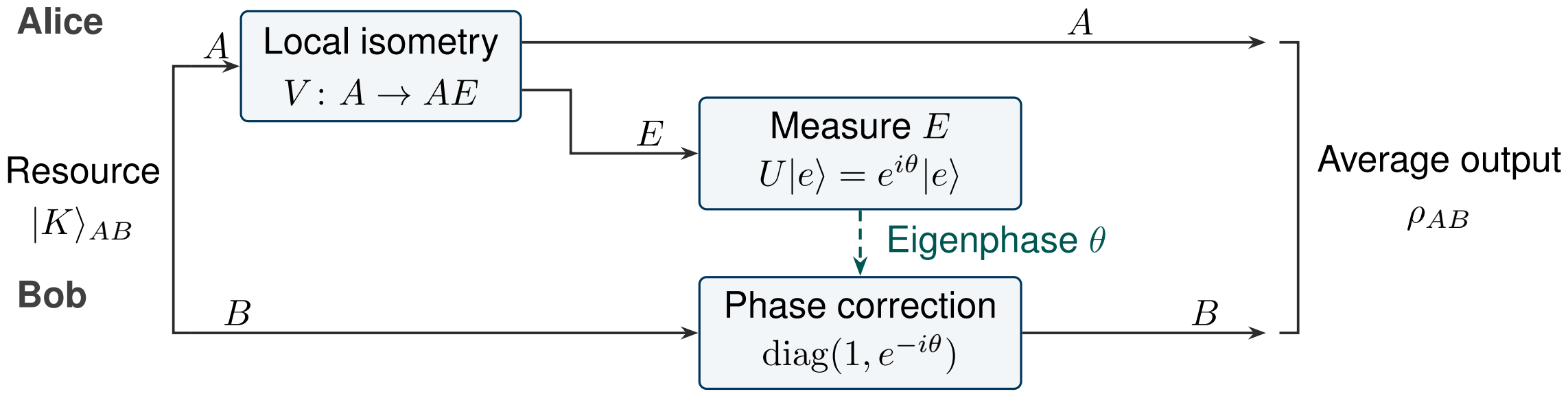
\begin{figure}[tb]
\centering
% Begin figures-state.tex
\begin{tikzpicture}[
    x=1cm,y=1cm,font=\small,
    wire/.style={draw=black!83,line width=.7pt},
    quantum/.style={wire,-{Stealth[length=1.7mm,width=1.25mm]}},
    classical/.style={draw=mycyan!90!black,line width=.8pt,dash pattern=on 3pt off 2pt,
                      -{Stealth[length=1.9mm,width=1.4mm]}},
    gate/.style={draw=myblue!78!black,fill=myblue!5,rounded corners=2pt,
                 line width=.6pt,align=center,inner xsep=6pt,inner ysep=4pt},
    party/.style={font=\sffamily\bfseries\small,text=black!75,inner sep=0pt,anchor=west},
    port/.style={font=\small,inner sep=1.8pt},
    terminal/.style={align=center,inner sep=3pt}
]
% The upper and lower ports of the left bracket belong to Alice and Bob.
\node[party] at (0,2.97) {Alice};
\node[party] at (0,.33) {Bob};
\draw[wire] (1.70,2.53) -- (1.52,2.53) -- (1.52,-.04) -- (1.70,-.04);
\node[terminal,anchor=east] at (1.51,1.24)
  {{\sffamily Resource}\\[2pt]$\lvert K\rangle_{AB}$};

\node[gate,minimum width=2.38cm,minimum height=1.06cm] (iso) at (3.52,2.53)
  {{\sffamily Local isometry}\\[2pt]$V\colon A\to AE$};
\draw[quantum] (1.70,2.53) -- (iso.west) node[midway,above,port] {$A$};

\node[gate,minimum width=3.10cm,minimum height=.79cm] (meas) at (8.14,1.69)
  {{\sffamily Measure $E$}\\[1pt]$U\lvert e\rangle=e^{i\theta}\lvert e\rangle$};
\draw[quantum] ([yshift=-.23cm]iso.east) -- (5.35,2.30) |- (meas.west)
  node[pos=.81,above,port] {$E$};
\draw[quantum] ([yshift=.23cm]iso.east) -- (12.05,2.76)
  node[near end,above,port] {$A$};

\node[gate,minimum width=3.10cm,minimum height=.79cm] (corr) at (8.14,-.04)
  {{\sffamily Phase correction}\\[1pt]$\operatorname{diag}(1,e^{-i\theta})$};
\draw[quantum] (1.70,-.04) -- (corr.west) node[pos=.09,above,port] {$B$};
\draw[classical] (meas.south) -- (corr.north)
  node[midway,right=3pt,font=\small\sffamily,text=mycyan!90!black] {Eigenphase $\theta$};
\draw[quantum] (corr.east) -- (12.05,-.04) node[near end,above,port] {$B$};

\draw[wire] (12.18,2.76) -- (12.36,2.76) -- (12.36,-.04) -- (12.18,-.04);
\node[terminal,anchor=west] at (12.43,1.36)
  {{\sffamily Average output}\\[2pt]$\rho_{AB}$};
\end{tikzpicture}
\space % Preserve the original space at the figure input boundary.
% End figures-state.tex

\caption{One-way preparation of $\rho_{AB}$ from $\ket K$. Alice applies the isometry $V$ and measures $E$ in an eigenbasis of $U$. The dashed arrow carries the eigenphase $\theta$ to Bob, whose correction cancels the factor $e^{i\theta}$ on the $\ket1_B$ component. Averaging the corrected branches gives $\rho_{AB}$.}
\label{fig:state}
\end{figure}

\begin{proof}
Choose Bob's measurement axis on a great circle perpendicular to the Bloch vector of $\rho_B$, taking any great circle if the vector vanishes. Bob's outcomes are then equiprobable. Let $\tau_0,\tau_1$ be Alice's conditional states for these outcomes. The difference $\Tr\tau_0^2-\Tr\tau_1^2$ is continuous along the circle and changes sign when the axis is reversed, because reversal exchanges the outcomes. Hence some axis gives equal purities and, for qubits, equal determinants.

In an eigenbasis of $\tau_0-\tau_1$, the two conditional states have the same off-diagonal entry $z$. We may choose such a basis in which
\[
 \tau_0=\begin{pmatrix}x&z\\\bar z&1-x\end{pmatrix},
 \qquad
 \tau_1=\begin{pmatrix}1-x&z\\\bar z&x\end{pmatrix}.
\]
Indeed, if $\tau_0\ne\tau_1$, their first diagonal entries differ, and equality of the determinants forces those entries to sum to one. If $\tau_0=\tau_1$, a basis unbiased to their common eigenbasis gives $x=1/2$. Multiplying the diagonal entries by Bob's outcome probability $1/2$ gives the joint probabilities in Eq.~\eqref{eq:state-balanced-probs}.

Let $f=F(\tau_0,\tau_1)$, where $F(\rho,\sigma)=\|\sqrt{\rho}\sqrt{\sigma}\|_1$ denotes the root fidelity. Squaring the sum of the two singular values of $\sqrt{\tau_0}\sqrt{\tau_1}$ gives
\[
 f^2=\Tr(\tau_0\tau_1)+2\sqrt{\det\tau_0\det\tau_1}
 =4x(1-x).
\]
Thus $f=2\sqrt{x(1-x)}$, and Bob's marginal of $\ket K$ in Eq.~\eqref{eq:state-balanced-probs} is $K_B=\tfrac12\left(\begin{smallmatrix}1&f\\f&1\end{smallmatrix}\right)$.

In Bob's measurement basis, a purification of $\rho_{AB}$ takes the form
$(\ket{u}_{AE}\ket{0}_B+\ket{v}_{AE}\ket{1}_B)/\sqrt2$.
The normalized vectors $\ket u$ and $\ket v$ purify $\tau_0$ and $\tau_1$, respectively. By Uhlmann's theorem~\cite{uhlmann}, there is a unitary $U$ on $E$ such that $\langle u|(I_A\otimes U)|v\rangle=f$. Replace $\ket v$ in the second branch by $(I_A\otimes U)\ket v$. The resulting state and $\ket K$ both purify $K_B$, so a local isometry $V:A\to AE$ on Alice's side takes $\ket K$ to this state.

Alice measures $E$ in an eigenbasis of $U$. For an outcome $\ket e$ with $U\ket e=e^{i\theta}\ket e$, the factor $e^{i\theta}$ multiplies the $\ket1_B$ component of the conditional state. Alice sends $\theta$ to Bob, whose correction $\operatorname{diag}(1,e^{-i\theta})$ cancels the phase. Averaging over outcomes now amounts to tracing $E$ out of the original purification, giving $\rho_{AB}$ (Figure~\ref{fig:state}). LOCC monotonicity gives $\EF(\rho_{AB})\le E(K)$. Equivalently, $C(\rho_{AB})\le C(K)=|2x-1|$, since $W$ is increasing and the pure-state concurrence is twice the absolute determinant of the coefficient matrix.
\end{proof}

\subsection{Entropy of the four blocks}
\label{sec:state-block-entropy}

For a pure extension $\Omega_{AA'BB'}$ of $\rho_{AB}$, the measurements from Lemma~\ref{lem:preparation} leave a pure-state ensemble on $A'B'$. We apply Lin's entropy bound to the four blocks of the coefficient matrix of $\Omega$ in these measurement bases.

\begin{boxlemma}[Balanced block entropy, Lin~\cite{lin}]\label{lem:balanced}
Let $M$ have Hilbert--Schmidt norm one and partition it into four rectangular blocks $M_{ij}$ of the same size, indexed by $i,j\in\{0,1\}$. Suppose the probabilities $p_{ij}=\|M_{ij}\|_2^2$ satisfy Eq.~\eqref{eq:state-balanced-probs}, and set $\omega_{ij}=M_{ij}M_{ij}^{\dagger}/p_{ij}$ whenever $p_{ij}>0$. Then
\begin{equation}
 S(MM^\dagger)\geq E(K)+\sum_{i,j}p_{ij}S(\omega_{ij}),
 \label{eq:state-block-entropy}
\end{equation}
where $\ket K$ is defined in Eq.~\eqref{eq:state-balanced-probs} and zero-weight terms are omitted.
\end{boxlemma}

\begin{proof}
Write $M=X+Y$, where $X$ contains the diagonal blocks and $Y$ the off-diagonal blocks. Negating the second block row and then the second block column takes $X+Y$ to $X-Y$ without changing the singular values. For $t\geq 2$, write $\|\cdot\|_t$ for the Schatten $t$-norm. Applying the Schatten--Hanner inequality~\cite{hanner} to $X$ and $Y$, padded with zeros to square matrices if necessary, gives
\begin{equation}
 \|M\|_t\leq L(t;r_t,s_t),\qquad
 L(t;r,s)=\left(\frac{(r+s)^t+|r-s|^t}{2}\right)^{1/t},
 \quad r_t=\|X\|_t,\quad s_t=\|Y\|_t.
 \label{eq:state-hanner}
\end{equation}
Set $y=1-x$. Then $r_2=\sqrt{x}$ and $s_2=\sqrt{y}$, so the two sides of Eq.~\eqref{eq:state-hanner} coincide at $t=2$. We can therefore compare the right derivatives of their base-two logarithms at this point.

For a fixed nonzero matrix $Z$, differentiating the sum of the $t$th powers of its singular values gives
\[
 \left.\frac{d}{dt}\log_2\|Z\|_t\right|_{t=2}
   =-\tfrac14 S\!\left(ZZ^\dagger/\|Z\|_2^2\right).
\]
To differentiate the right-hand side, first fix $r=\sqrt{x}$ and $s=\sqrt{y}$. Then $L(t;r,s)=2^{1/2-1/t}\|D\|_t$, where
\[
 D=\frac1{\sqrt{2}}\begin{pmatrix}\sqrt{x}&\sqrt{y}\\ \sqrt{y}&\sqrt{x}\end{pmatrix},
 \qquad \operatorname{spec}(DD^\dagger)
       =\left\{\tfrac12+\sqrt{xy},\,\tfrac12-\sqrt{xy}\right\}.
\]
Since $D$ is the coefficient matrix of $\ket K$, we have $S(DD^\dagger)=E(K)$. The partial derivative of $\log_2 L$ with respect to $t$ at $t=2$ is therefore $(1-E(K))/4$. For $0<x<1$, the chain rule gives a second term from the variation of $r_t$ and $s_t$. Since $L(2;r,s)=\sqrt{r^2+s^2}$, that term is
\[
 x\left.\frac{d}{dt}\log_2 r_t\right|_{t=2}
 +y\left.\frac{d}{dt}\log_2 s_t\right|_{t=2}
 =-\tfrac14\!\left[xS(XX^\dagger/x)+yS(YY^\dagger/y)\right].
\]
Comparing the right derivatives in Eq.~\eqref{eq:state-hanner} and multiplying by $-4$ gives
\[
 S(MM^\dagger)\geq E(K)-1+xS(XX^\dagger/x)+yS(YY^\dagger/y).
\]
In each of $XX^\dagger/x$ and $YY^\dagger/y$, the two diagonal blocks have equal trace. The entropy formula for a direct sum therefore gives
$xS(XX^\dagger/x)+yS(YY^\dagger/y)=1+\sum_{ij}p_{ij}S(\omega_{ij})$.
Substitution proves Eq.~\eqref{eq:state-block-entropy} for $0<x<1$. This includes $x=1/2$, since the first derivatives of $|r-s|^t$ vanish at $r=s$ for $t$ near $2$. If $x=0$ or $x=1$, $\ket K$ is maximally entangled and $MM^\dagger$ is block diagonal with two blocks of trace $1/2$. The direct-sum entropy formula then gives equality.
\end{proof}

\begin{proof}[Proof of Theorem~\ref{thm:state}]
Suppose first that $\Omega$ is pure. Use the measurement bases from Lemma~\ref{lem:preparation} for its marginal $\rho=\Omega_{AB}$, and write $M$ for the coefficient matrix of $\Omega$ across $AA':BB'$ in these bases. For $p_{ij}>0$, the block $M_{ij}/\sqrt{p_{ij}}$ represents a pure conditional state $\phi_{ij}$ on $A'B'$ with $A'$ marginal $\omega_{ij}$. Since $\sum_{ij}p_{ij}\phi_{ij}=\Omega_{A'B'}$, the average conditional entanglement is at least $\EF(A':B')_\Omega$. Combining Eq.~\eqref{eq:state-block-entropy} with $E(K)\ge \EF(A:B)_\Omega$ gives
\[
 S(\Omega_{AA'})\geq E(K)+\sum_{ij}p_{ij}E(\phi_{ij})
 \geq \EF(A:B)_\Omega+\EF(A':B')_\Omega .
\]
For mixed $\Omega$, apply the pure-state bound to each member of an ensemble, choosing the measurement bases separately for each member. Convexity of $\EF$ on each marginal bounds the resulting average from below by the right-hand side of Eq.~\eqref{eq:state-ssa}. Minimizing over ensembles gives the claim.

When $\Omega=\rho\otimes\tau$, product ensembles give the reverse inequality, proving additivity. Iteration gives $\EF(\rho^{\otimes n})=n\EF(\rho)$ for all $n$. The regularized formula for state preparation cost~\cite{hht} now yields $\EC(\rho)=\EF(\rho)$, and Wootters' formula~\cite{wootters} gives $\EF(\rho)=W(C(\rho))$.
\end{proof}
% End statebody.tex

\FloatBarrier
\end{document}